\pdfoutput=1
\documentclass[aps,prx,twocolumn,10pt,superscriptaddress,longbibliography,floatfix]{revtex4-2}

\usepackage{amsmath}
\usepackage{amsthm}
\usepackage{newtxtext,newtxmath}
\usepackage{graphicx}
\usepackage{booktabs}
\usepackage{multirow}
\usepackage{array}
\usepackage{xcolor}
\usepackage{microtype}
\usepackage{enumitem}
\usepackage{placeins}
\usepackage{adjustbox}
\usepackage{hyperref}

\hypersetup{
    colorlinks=true,
    linkcolor=blue!70!black,
    citecolor=blue!70!black,
    urlcolor=blue!70!black
}

\newcommand{\TwoQ}{\mathrm{2Q}}

\begin{document}
\raggedbottom

\title{An Efficient, Universal and Scalable Quantum Circuit Optimizer}

\author{Tao Zhang}
\affiliation{Intelligent Quantum Inception Co., Ltd., Haidian, Beijing 100085, China.}
\affiliation{Chen-Ning Yang Institute for Advanced Study, Tsinghua University, Beijing 100084, China.}
\affiliation{Beijing Key Laboratory of Cold Atom Quantum Computation, Tsinghua University, Beijing 100084, China.}

\author{Linghui Chen}
\affiliation{Intelligent Quantum Inception Co., Ltd., Haidian, Beijing 100085, China.}
\affiliation{Beijing Key Laboratory of Cold Atom Quantum Computation, Tsinghua University, Beijing 100084, China.}

\author{Hui Zhai}
\affiliation{Department of Physics and State Key Laboratory of Low Dimensional Quantum Physics,\\Tsinghua University, Beijing 100084, China.}
\affiliation{Chen-Ning Yang Institute for Advanced Study, Tsinghua University, Beijing 100084, China.}
\affiliation{Beijing Key Laboratory of Cold Atom Quantum Computation, Tsinghua University, Beijing 100084, China.}

\date{\today}

\begin{abstract}

Efficient quantum circuit optimization is essential for both near-term and fault-tolerant quantum computing. However, existing optimizers struggle to simultaneously achieve universality, scalability, and high optimization performance. Here, we present a quantum circuit optimization algorithm \textit{LuWu} based on the ZX-calculus, discovered through a human-AI collaboration. By operating directly in the ZX-calculus, the optimizer guarantees exact unitary equivalence without requiring circuit verification and applies universally to general quantum circuits. Its runtime scales nearly linearly with the number of gates, and the performance is nearly unchanged with the increase in the number of gates, enabling scalability to large circuits. On 131 unseen large-scale benchmarks reaching 8,192 qubits, it reduces $T$ gates on average by $\sim 57\%$, two-qubit gates by $\sim 28\%$, total gates by $\sim 51\%$, and circuit depth by $\sim 47\%$, consistently outperforming widely used or recently developed circuit optimizers. Moreover, optimization rules discovered on small circuits generalize directly to large-scale circuits. Our optimizer further extends naturally to non-unitary and dynamic quantum circuits. The working principles underlying this optimization algorithm are also discussed.

\end{abstract}

\maketitle

Quantum circuit optimization aims to reduce three core physical costs: non-Clifford \(T\) gates, two-qubit entangling gates, and circuit depth. These resources govern both fault-tolerant space-time overhead~\cite{Bravyi2012Distillation,Litinski2019GameSurfaceCodes,Gidney2024Cultivation} and practical execution on noisy hardware~\cite{Preskill2018NISQ}. In practice, however, minimizing one metric often degrades another. Designing a single automated optimizer that simultaneously lowers all three costs across general large-scale quantum circuits remains a central challenge.

Large language models (LLMs) combined with evolutionary search have produced circuits that outperform decades of manual engineering~\cite{Khattar2026KickMix,Gu2026LLMQuantumCircuits,Li2026RSA2048}. However, LLM circuit generation requires equivalence verification, and direct state-vector verification requires memory that grows exponentially with the number of qubits~\cite{Janzing2005QMA}. To mitigate this issue, Khattar \emph{et al.} introduced the kickmix verifier framework~\cite{Khattar2026KickMix}, and Gu \emph{et al.} combined evolutionary search with automated programmatic verification to discover reversible circuit architectures~\cite{Gu2026LLMQuantumCircuits}. However, kickmix restricts circuits to classical reversible logic, diagonal phase gates, and measurement-based uncomputation. Every computational basis state maps to a single basis state, \(|x\rangle \mapsto e^{i\phi(x)}|f(x)\rangle\), and this restriction excludes universal quantum algorithms that rely on coherent superposition.

Another class of existing quantum circuit optimizers does not require equivalence verification. For instance, PyZX~\cite{Kissinger2020PyZX,Duncan2020GraphTheoretic,Kissinger2020ReducingT} and QuiZX~\cite{Kissinger2022QuiZX} use the ZX-calculus representation~\cite{Coecke2011ZX}, which provides a powerful graphical language for quantum computation. Because ZX diagrams can represent arbitrary linear maps on qubit systems, they naturally overcome the universality restriction above. Other quantum optimizers of this type include phase-folding optimizers such as Feynman~\cite{Amy2014TPar,Amy2019Feynman} and VOQC~\cite{Nam2018Automated,Hietala2021VOQC}, equivalence-class superoptimizers such as Quartz~\cite{Xu2022Quartz} and GUOQ~\cite{Xu2025GUOQ}, and general-purpose industrial frameworks such as TKET~\cite{Sivarajah2020TKET} and Qiskit optimization level 3 (O3)~\cite{JavadiAbhari2024Qiskit}.

\begin{figure*}[t]
\centering
\includegraphics[width=0.89\textwidth]{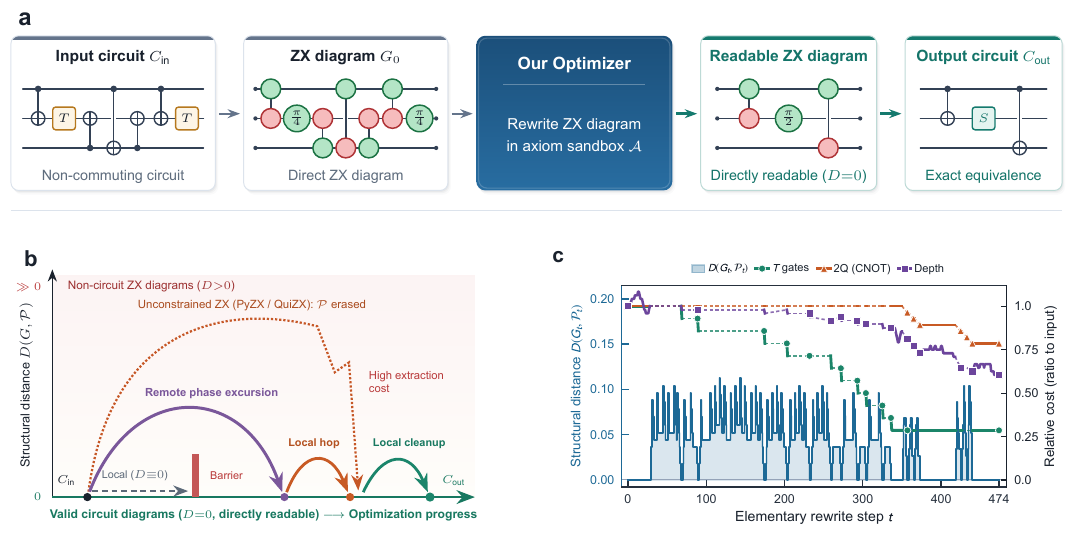}
\caption{\textbf{Method and Mechanism.} (a) \textbf{Verifier-free optimization workflow.} An input circuit $C_{\mathrm{in}}$ over a universal gate set translates directly into a ZX diagram $G_0$. Our evolved optimizer rewrites $G_0$ strictly through elementary ZX rules in the fixed axiom sandbox $\mathcal{A}$, guaranteeing exact unitary equivalence without resorting to a verifier or state simulation, and terminates on a directly readable diagram yielding $C_{\mathrm{out}}$ in linear time. (b) \textbf{Three optimization strategies illustrated in ZX diagram space.} Quantum circuit optimizers are organized by structural distance $D$, which measures how far a ZX diagram $G$ deviates from a directly readable circuit along qubit wires $\mathcal{P}$. Local optimizers remain pinned to $D \equiv 0$. Unconstrained ZX simplifiers dive into unstructured $D \gg 0$ graphs, far from a circuit-like structure. Our optimizer discovered by LLM makes bounded excursions into $D > 0$ diagrams and returns directly to $D = 0$. (c) \textbf{Measured excursion trajectory and circuit cost reductions.} Example optimization trace showing structural distance $D$ (left axis, blue) alongside normalized $T$-gate count, two-qubit CNOT count, and circuit depth relative to the input (right axis). Solid segments lie on valid circuits ($D = 0$), while dashed segments interpolate across transient $D > 0$ excursions.}
\label{fig:framework}
\end{figure*}

Here we report a verification-free and scalable quantum circuit optimizer developed through a human-AI collaboration involving a team of LLM agents. The most important human contribution is the idea of evolving a deterministic optimizer restricted to a fixed library of elementary ZX-calculus axioms, rather than generating arbitrary circuits and verifying unitary equivalence afterward. Since every elementary axiom preserves the underlying linear map, exact unitary equivalence is guaranteed by construction, without an equivalence verifier or the exponential cost of state simulation. Analyzing the rewrite trajectories discovered by the LLMs reveals that the optimizer makes brief, bounded excursions into non-circuit ZX diagrams and returns each excursion directly to a readable circuit. This strategy captures nonlocal cancellations while avoiding global graph extraction. On 131 unseen large-scale benchmarks reaching 8,192 qubits, our optimizer reduces \(T\) gates on average by $\sim 57\%$, two-qubit gates by $\sim 28\%$, total gates by $\sim 51\%$, and circuit depth by $\sim 47\%$, outperforming widely used or recently developed circuit optimizers. Moreover, optimization rules discovered solely on 81 small circuits of at most 28 qubits generalize directly to the 131 unseen circuits up to 8,192 qubits. Thus, our optimizer, called \textit{LuWu}~\cite{LuWuEtymology}, strikes a balance among efficiency, universality, and scalability.

\textit{Framework and Mechanism.}
Any \(n\)-qubit quantum circuit \(C_{\mathrm{in}}\) over a universal gate set translates directly into an open ZX diagram \(G_0\). The diagram represents gates as colored nodes, green \(Z\) spiders and red \(X\) spiders, arranged along \(n\) qubit wires, with plain and Hadamard edges encoding CNOT and CZ gates~\cite{Coecke2011ZX,vanDeWetering2020ZXWorking}. Every diagram edit is restricted to a fixed sandbox \(\mathcal{A}\) that exposes a sound subset of 17 elementary ZX-calculus rewrite rules (axioms and derived local rules~\cite{Coecke2011ZX,Jeandel2018CliffordTComplete,Vilmart2019NearOptimal,Duncan2020GraphTheoretic}) [see Fig.~\ref{fig:framework}(a)]. Instead of invoking language models or reinforcement-learning policies~\cite{Riu2025RLZX,ZhangChen2026MLZX} for every gate edit during optimization, we adopt an offline evolutionary code-discovery workflow~\cite{RomeraParedes2024FunSearch,Novikov2025AlphaEvolve} that uses four specialized agents to evolve a deterministic optimizer within this axiom sandbox. Once evolution is complete, the optimizer runs deterministically with no runtime language-model calls.

To illustrate the differences among compiler strategies, we adopt a normalized structural distance \(D(G,\mathcal{P}) = N_{\mathrm{unc}}/\max(1,N_0) + (C+E_{\mathrm{inc}})/\max(1,E_0)\) along a candidate wire path family \(\mathcal{P}\)~\cite{ZhangChen2026MLZX,LuWuRepo}, where \(N_0\) and \(E_0\) are input vertex and edge counts and the three terms quantify non-circuit features that hinder direct readout: spiders \(N_{\mathrm{unc}}\) outside \(\mathcal{P}\), edges \(E_{\mathrm{inc}}\) violating local CNOT or CZ gate rules, and causal-cycle excess \(C\) across wire paths. When \(D=0\), every spider lies on a unique wire in a valid causal order, so the circuit can be read out layer by layer in linear time. As illustrated in Fig.~\ref{fig:framework}(b), this criterion separates quantum compilers into three types. Local optimizers remain strictly at \(D\equiv0\), which restricts their search space. Unconstrained ZX simplifiers explore highly unstructured graphs with \(D\gg0\), leading to high circuit-readout overhead. The advantage of our compiler discovered by LLMs lies in the fact that it achieves a balance between these two regimes. Starting from \(D=0\), it moves selected subgraphs into transient \(D>0\) states and returns each excursion to \(D=0\) frequently, avoiding the evolution into the deep $D\gg 0$ region. As evidence of this mechanism, Fig.~\ref{fig:framework}(c) shows a sequence of such bounded excursions, each starting and ending at \(D=0\).

\textit{Results.}
To benchmark universality, scalability, and optimization quality under uniform conditions, we evaluate all 34 cumulative generations discovered by the agent team within a unified implementation. Specifically, starting from an initial baseline (G0), the agent team iterates through 32 evolutionary discovery rounds (G1 through G32). Once unseen-circuit gate and depth reductions converge to a plateau across G22 to G32, we direct the agents to perform one dedicated acceleration round focused solely on data structures and scheduling internals, yielding generation G33, which we refer to as \textit{LuWu}. All unitary benchmarks were run on Intel Xeon Platinum 8378HC nodes and scored over an identical native gate set. We collect 212 public benchmark circuits (10.64 million input gates across nine public benchmark collections, e.g., Refs.~\cite{Nam2018Automated,Amy2019Feynman,Quetschlich2023MQTBench,Li2023QASMBench,Hietala2021VOQC,Sawaya2024HamLib,Ruiz2025AlphaTensorQuantum}) across a wide range of qubit counts and separate them into a small discovery circuit dataset of 81 circuits of at most 28 qubits and a disjoint large circuit dataset of 131 unseen circuits spanning 12 to 8,192 qubits (including 38 circuits from algorithm families with zero instances in the discovery set). For any circuit set $\mathcal{B}$ and metric $M \in \{T, \TwoQ, \mathrm{Tot}, \mathrm{Dep}\}$, where $M$ denotes the $T$-gate (or non-Clifford rotation) count, two-qubit gate count, total gate count, or circuit depth, we compute the aggregate percentage reduction over summed totals,
\begin{equation}
\label{eq:agg_components}
R_M = 100\% \times \frac{\sum_{C\in\mathcal{B}} M_{\mathrm{in}}(C) - \sum_{C\in\mathcal{B}} M_{\mathrm{out}}(C)}{\sum_{C\in\mathcal{B}} M_{\mathrm{in}}(C)},
\end{equation}
where $M_{\mathrm{in}}(C)$ and $M_{\mathrm{out}}(C)$ are the input and optimized values of circuit $C$, with output SWAP gates counted as three CNOTs in $R_{\TwoQ}$ and $R_{\mathrm{Tot}}$ and evaluated at pre-expansion parallel depth in $R_{\mathrm{Dep}}$. We note that evaluating on each of the 131 unseen circuits individually and taking per-circuit medians yields percentage reductions of $43\%$ ($T$), $19\%$ (2Q), $40\%$ (total), and $46\%$ (depth). In what follows, we evaluate optimizer performance directly through these four individual metrics $R_T$, $R_{\TwoQ}$, $R_{\mathrm{Tot}}$, and $R_{\mathrm{Dep}}$. Complete formal definitions, benchmark tables, evaluation protocols, and verification details are provided in the companion technical appendix and repository~\cite{LuWuRepo}.

\begin{figure}[t]
\centering
\includegraphics[width=0.98\columnwidth]{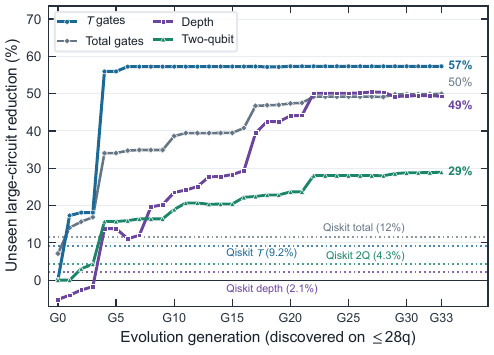}
\caption{\textbf{Small-to-large generalization across evolutionary generations.} Aggregate $T$-gate, total-gate, depth, and two-qubit gate reductions from G0 through G33 on the 130 unseen large circuits up to 8,192 qubits completed by Qiskit 1.4.5 O3, for rewrite rules discovered solely on the 81 small circuits ($\le 28$ qubits). Dotted horizontal lines show Qiskit 1.4.5 O3 over the same native gate set (\texttt{BasicBasis}) on the same 130 circuits as a reference baseline.}
\label{fig:evolution}
\end{figure}

We first track how optimization rules discovered on small circuits generalize across generations to the 130 unseen large circuits up to 8,192 qubits completed by Qiskit 1.4.5 O3. Figure~\ref{fig:evolution} plots Qiskit 1.4.5 O3 over the same native gate set (\texttt{BasicBasis}) as dotted reference lines. Across all discovery generations (G0 to G32), these large circuits remain completely unseen by the agent team. In early generations (G0 to G12), long-range $T$-gate cancellation already lifts the $T$-gate reduction on the unseen large circuits to $57\%$, accompanied by initial gains from local two-qubit simplifications and layer-by-layer readout. In subsequent generations (G13 to G32), restricted exclusively to the 81 small circuits of at most 28 qubits, the agents discover higher-order algebraic rewrites and subcircuit resynthesis rules that elevate the unseen two-qubit, total-gate, and depth reductions to $29\%$, $50\%$, and $49\%$, respectively. All four metrics plateau from G22 to G32, after which the dedicated acceleration round (G32 to G33) reduces runtime while preserving optimization quality. Thus, rules discovered on small circuits generalize directly to thousands of qubits, confirming that they capture scale-independent algebraic structure.

\begin{figure*}[t]
\centering
\includegraphics[width=0.94\textwidth]{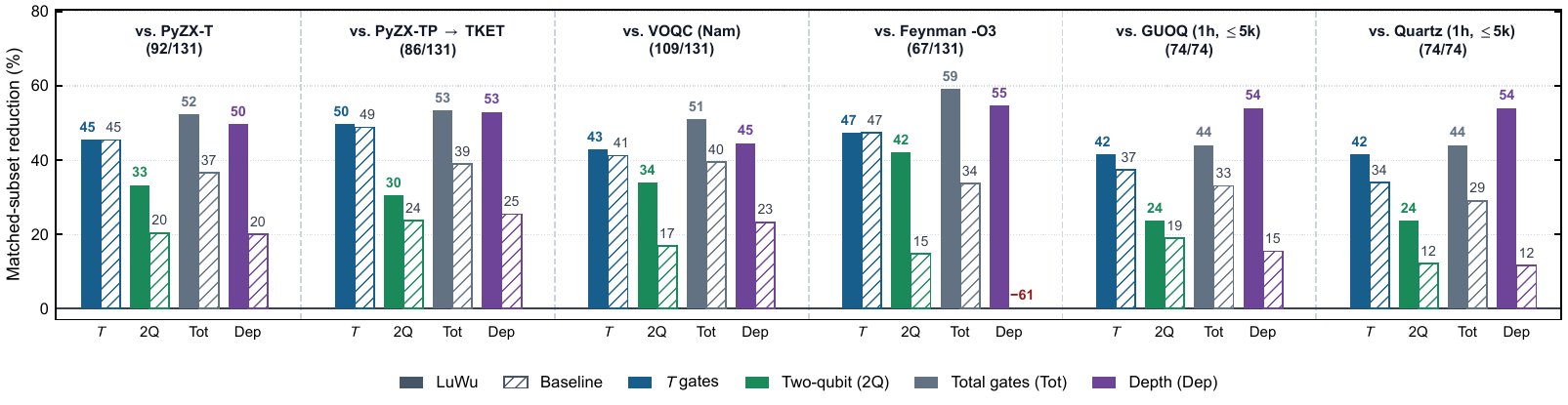}
\caption{\textbf{Cross-optimizer comparison on matched timeout-free subsets.} Per-metric reductions ($T$ gates, two-qubit gates, total gates, and circuit depth) comparing \textit{LuWu} (solid bars) against six representative circuit optimizers (hatched bars), evaluated strictly on each baseline's timeout-free completed subset after exact native-basis canonicalization. Left four panels (completed subsets out of 131 within a 240-second per-circuit cutoff): PyZX 0.10.0 Teleport with \texttt{basic\_optimization} (PyZX-T, 92/131), PyZX Teleport into TKET 1.22.0 \texttt{FullPeepholeOptimise} (PyZX-TP $\to$ TKET, 86/131), Coq-verified VOQC 0.3.0 \texttt{optimize\_nam} (109/131), and Feynman 0.1.0.0 \texttt{-O3} (67/131). Right two panels (official 1-hour per-circuit budget on $\le 5{,}000$-gate unseen circuits, $N=74$): exact superoptimizers GUOQ 1.0 (74/74) and Quartz 0.1.0 with built-in rotation merging (74/74).}
\label{fig:comparison}
\vspace{-4pt}
\end{figure*}

Next, we benchmark \textit{LuWu} against six strong optimizers spanning ZX-calculus, phase folding, formal verification, and superoptimization: PyZX 0.10.0 Teleport~\cite{Kissinger2020ReducingT}, PyZX Teleport into TKET 1.22.0 \texttt{FullPeepholeOptimise}~\cite{Sivarajah2020TKET}, Coq-verified VOQC (\texttt{mlvoqc} 0.3.0, \texttt{optimize\_nam})~\cite{Nam2018Automated,Hietala2021VOQC}, Feynman 0.1.0.0 (\texttt{-purecircuit -O3})~\cite{Amy2014TPar,Amy2019Feynman}, GUOQ 1.0 (\texttt{wisq} 0.2.7, official exact NAM mode)~\cite{Xu2025GUOQ}, and Quartz 0.1.0 (official rotation merging with the NAM 5-3 ECC set)~\cite{Xu2022Quartz}. Because the first four baselines time out on subsets of the largest circuits under a uniform per-circuit time limit whereas \textit{LuWu} completes all 131/131 circuits, Fig.~\ref{fig:comparison} compares every pair on each baseline's completed subset. \textit{LuWu} matches or exceeds every baseline in $T$-gate reduction while achieving substantially larger simultaneous reductions in two-qubit gates, total gates, and circuit depth. Giving anytime superoptimizers GUOQ and Quartz (both optimizing total gate count) their full 1-hour budget per circuit across all 74 unseen circuits up to 5,000 gates (74 CPU-hours each versus 1.8 seconds total for \textit{LuWu}), \textit{LuWu} still outperforms both across all four metrics.

To ensure a fair comparison over the same native gate set as \textit{LuWu}, we eliminate two basis-translation artifacts. First, because TKET merges single-qubit gates into Euler-angle blocks that would otherwise split each Hadamard gate $H$ into multiple rotations and can insert implicit wire swaps, we disable swap insertion in TKET and explicitly preserve exact one- and two-gate native operators (including $H$) and rotation angles when converting TKET outputs. Second, because VOQC, Feynman, GUOQ, and Quartz operate in the $\{H, X, R_z, \mathrm{CNOT}\}$ basis and must expand $\mathrm{CZ}$ and $R_x$ gates using extra Hadamards, we apply an exact linear-time pass that folds $H\text{--}\mathrm{CNOT}\text{--}H \to \mathrm{CZ}$, $H\text{--}R_z\text{--}H \to R_x$, and $H\text{--}H \to I$ back into our native gate set.

\begin{figure}[tbp]
\centering
\includegraphics[width=0.95\columnwidth]{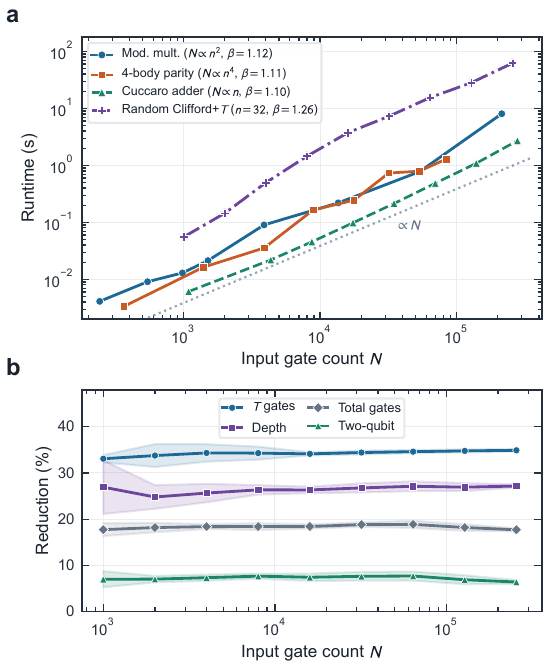}
\caption{\textbf{Runtime scaling and optimization stability versus gate count $N$.} (a) Single-core runtime of \textit{LuWu} versus $N$ across $\mathrm{GF}(2^m)$ modular multiplication ($N \propto n^2$), synthetic four-body parity-gadget circuits ($N \propto n^4$), Cuccaro adders ($N \propto n$, up to 16,386 qubits), and random Clifford+$T$ circuits ($n=32$, 5-seed medians), with power-law fits $t \propto N^{\beta}$ ($N \ge 10^3$) and a linear guide ($\propto N$, dotted). (b) All four reduction metrics (5-seed means) versus $N$ for \textit{LuWu} on random Clifford+$T$ circuits. The random circuit parameters are $n=32$, $p_H=0.2$, $p_T=0.2$, and $p_{\mathrm{CNOT}}=0.6$. For each size, 5 seeds are used. The shaded region represents $\pm 1$ standard deviation.}
\label{fig:scaling}
\end{figure}

Finally, we examine how runtime, peak memory consumption, and optimization quality scale directly with the input gate count $N$ (Fig.~\ref{fig:scaling}). In Fig.~\ref{fig:scaling}(a), we evaluate four benchmark families spanning structured quantum algorithms and unstructured random circuits: $\mathrm{GF}(2^m)$ modular multiplication ($N \propto n^2$, $243$ to $213{,}883$ gates), synthetic four-body parity-gadget circuits capturing Jordan-Wigner two-body chemistry scaling ($N \propto n^4$, $366$ to $83{,}715$ gates), Cuccaro adders ($N \propto n$, reaching $16{,}386$ qubits and $278{,}529$ gates), and random Clifford+$T$ circuits ($n=32$, $1{,}000$ to $256{,}000$ gates). Fitting $t \propto N^{\beta}$ for $N \ge 10^3$ confirms nearly linear runtime scaling across every structured and unstructured family ($\beta \in [1.10, 1.26]$). To verify that memory usage also remains well behaved at scale, we measured exact per-circuit peak resident memory (\texttt{VmHWM}) in isolated fresh processes across all four families from $N = 10^3$ to $2.79 \times 10^5$ gates. Incremental peak memory scales nearly linearly with $N$ ($\propto N^{\gamma}$ with $\gamma \in [0.87, 0.93]$, spanning $2.2$--$6.1\;\mathrm{KiB}$ per gate across $N \ge 10^3$ and converging to $2.2$--$3.7\;\mathrm{KiB}$ per gate at the largest tested circuits).

To test how optimization quality behaves at large gate counts on completely unstructured circuits never seen during discovery, Fig.~\ref{fig:scaling}(b) tracks all four metrics versus $N$ on canonical random Clifford+$T$ circuits ($n=32$, $p_H=0.2$, $p_T=0.2$, $p_{\mathrm{CNOT}}=0.6$, five random seeds per size) spanning $N = 10^3$ to $2.56 \times 10^5$ gates. Across more than two orders of magnitude in gate count, \textit{LuWu}'s reductions stay steady with no decay across all four metrics, remaining $33\%$--$35\%$ for $T$ gates, $25\%$--$27\%$ for circuit depth, $18\%$--$19\%$ for total gates, and $6.4\%$--$7.7\%$ for two-qubit gates. This confirms size-independent zero-shot generalization on unstructured circuits across two orders of magnitude in size. Moreover, \textit{LuWu} outperforms the competing circuit optimizers across random Clifford+$T$ benchmarks up to 1,024 qubits, as detailed in the companion technical appendix~\cite{LuWuRepo}.

Since the ZX-calculus extends naturally beyond unitary operators to mixed-state diagrams and general linear maps, we have also extended \textit{LuWu} to non-unitary and dynamic quantum circuits involving mid-circuit measurements, resets, discards, classical feedforward, and post-selection. Across 64 general linear-map benchmarks up to 1,024 qubits, this extension achieves 100\% optimization success with average reductions of $73\%$ in $T$ gates, $67\%$ in two-qubit gates, $75\%$ in total gates, and $67\%$ in two-qubit depth (detailed in the companion technical appendix and public repository~\cite{LuWuRepo}).

\textit{Summary.} In summary, we report a ZX-calculus-based quantum circuit optimizer discovered through a human-AI collaboration. It is verifier-free, universal, and scalable, and it outperforms widely used or recently developed quantum circuit optimizers across hundreds of benchmark circuits we have tested. In this work, we do not incorporate hardware information into the optimization. Future extensions include incorporating hardware-specific information, such as the high connectivity and parallelism of atom-array quantum computing platforms, into the rewriting cost objective, and upgrading the optimizer toward full compilers that can exploit the characteristics of each physical platform.

\vspace{-15pt}
\begin{acknowledgments}
We thank Xue Chen for providing ZX-calculus software code, and Yingfei Gu, Chengshu Li, Yadong Wu, Yuqing Wang, Xiaodi Li, and Juan Yao for helpful discussions. This work is supported by the National Natural Science Foundation of China under Grants No.~T2600146 (T.Z.), No.~12488301 (H.Z.), and No.~U23A6004 (H.Z.). We acknowledge the use of Gemini 4 Neon in the human-AI collaborative development of \textit{LuWu}, as well as AI assistance in polishing the manuscript. The authors take full responsibility for all scientific content and results.\par\smallskip\noindent
\textit{Code and data availability.} The \textit{LuWu} optimizer source code, benchmark scripts, summary evaluation data, and companion technical appendix are publicly available at \url{https://github.com/ZhangTao1999/LuWu_Quantum_Compiler}.
\end{acknowledgments}

\renewcommand{\bibfont}{\fontsize{6.8}{7.4}\selectfont\interlinepenalty=10000}
\bibliography{refs}

\end{document}